\documentclass[11pt,a4paper]{article}
\usepackage[utf8]{inputenc}
\usepackage{color}
\usepackage{doi}
\usepackage[T1]{fontenc}
\usepackage{amsmath,amssymb,amsfonts}
\usepackage{geometry}
\usepackage{cancel}

\begin{document}

\title{\bf An extended KdV eigenfunction equation with Temporal Modulation: Nonlinear Moving Boundary Problems Solvable via Ermakov--Painlev\'e II \\ Symmetry Reduction}
\author{
    Colin Rogers$^1$ and Sandra Carillo$^{2, 3}$ \footnote{\bf corresponding author,   email: sandra.carillo@uniroma1.it \& sandra.carillo@roma1.infn.it} \\
    \small $^1$University of New South Wales, Sydney, New South Wales, Australia \\
    \small $^2$ Dipartimento Scienze di Base e Applicate per l'Ingegneria \\
    \small Universit\`a di Roma  ``La Sapienza'', 16, Via A. Scarpa, 00161 Rome, Italy \\
    \small $^3$ Gr. Roma1, IV - Mathematical Methods in NonLinear Physics  (MMNLP)\\
    \small National Institute for Nuclear Physics (I.N.F.N.), Rome, Italy
}
\date{\today}

\maketitle

\begin{center}
\textbf{Abstract}
\end{center}

A novel extension of a canonical solitonic KdV eigenfunction equation is shown to admit hybrid Ermakov--Painlev\'e II  symmetry reduction. The latter allows the exact solution of a class of nonlinear moving boundary problems of Stefan-type.

\section{Introduction}

\quad In  Konopelchenko \cite{1}, solitonic eigenfunction equations and associated inverse spectral transform (IST) properties were treated in detail. 
B\"acklund and reciprocal-type transformations \cite{2,3} have been applied extensively in modern soliton theory, notably in the linkage of S-integrable equations and their hierarchies in 1+1-dimensions \cite{4,5,6,7}. In 2+1-dimensions the canonical Kadomtsev--Petviashvili, modified Kadomtsev--Petviashvili and 2+1-dimensional Dym equations and their hierarchies have been connected in \cite{8,9} via 2+1-dimensional reciprocal transformations of a kind originally introduced in \cite{10}.

In \cite{11}, a linkage was recorded between a reduction of a KdV eigenfunction equation set down in \cite{12}, namely
\begin{equation}
 w_t=w_{xxx}-3\frac{w_xw_{xx}}{w},
 \tag{1.1}
\end{equation}
and the canonical solitonic mKdV equation. In \cite{13}, a novel extension with a nonlinear temporal modulation of the mKdV equation was introduced which admits hybrid Ermakov--Painlev\'e II symmetry reduction of a type originally introduced in \cite{14}. A class of nonlinear moving boundary problems of Stefan-type was thereby shown to admit exact solution. Here, an extension of the KdV eigenfunction equation (1.1) is set down which likewise allows exact solution to a class of associated moving boundary problems via Ermakov--Painlev\'e II symmetry reduction.

\section{Ermakov--Painlev\'e II Symmetry Reduction}

Here, a novel extension of the KdV eigenfunction equation (1.1) is introduced, namely
\begin{equation}
w_t-w_{xxx}+3\frac{w_{xx}w_x}{w}
+\lambda(t+a)^k\left(\frac{w}{w_x}\right)^3w=0,
\qquad \lambda\in\mathbb{R}, %{\color{red} k\in\mathbb{Z}},
\tag{2.1}
\end{equation}
and symmetry reduction sought via the ansatz
\begin{equation}
\ln w=(t+a)^{m+n}\Psi\left(\frac{x}{(t+a)^n}\right),
\qquad m,n\in\mathbb{R}.
\tag{2.2}
\end{equation}
The latter yields
\begin{align}
&\frac{w_t}{w}
=(m+n)(t+a)^{m+n-1}\Psi
-n\xi(t+a)^{m+n-1}\Psi', \nonumber\\
&\frac{w_x}{w}=(t+a)^m\Psi', \qquad
\frac{w_{xx}}{w}-\frac{w_x^2}{w^2}
=(t+a)^{m-n}\Psi'', \tag{2.3}\\
&\frac{w_{xxx}}{w}
-\left(\frac{w_{xx}}{w}\right)\frac{w_x}{w}
-2\left(\frac{w_xw_{xx}}{w^2}\right)
+2\frac{w_x^3}{w^3}
=(t+a)^{m-2n}\Psi''' ,\nonumber\\
&\xi=x/(t+a)^n~.
\nonumber
\end{align}
%where $\xi=x/(t+a)^n$.
%
Use of the relations (2.3) in (2.1) yields
\begin{align}
&\left[(m+n)\Psi-n\xi\Psi'\right](t+a)^{m+n-1} w\nonumber\\
&\quad-\left[
\cancel{\left(\frac{w_{xx}}{w}\right)\frac{w_x}{w}}
+\cancel{2\left(\frac{w_xw_{xx}}{w^2}\right)}
-2\left(\frac{w_x^3}{w^3}\right)
+(t+a)^{m-2n}\Psi'''
\right]w \nonumber\\
&\quad+\cancel{3\frac{w_{xx}w_x}{w}}
+\lambda(t+a)^k\left(\frac{w}{w_x}\right)^3w=0.
\tag{2.5}
\end{align}
so that
\begin{align}
&[(m+n)\Psi-n\xi\Psi'] (t+a)^{m+n-1}
+2(t+a)^{3m}\Psi'^3-(t+a)^{m-2n}\Psi''' \nonumber\\
&\qquad+\lambda(t+a)^k(t+a)^{-3m}\Psi'^{-3}=0.
\tag{2.6}
\end{align}
Accordingly, with
\[
m=-\frac13,\qquad n=\frac13,
\tag{2.7}
\]
together with $k=-2$ there results
\begin{equation}
-n\xi\Psi'+2\Psi'^3-\Psi'''+\lambda\Psi'^{-3}=0.
\tag{2.8}
\end{equation}
whence, on setting $\Omega\equiv\Psi'$, the hybrid Ermakov--Painlev\'e II reduction
\begin{equation}
\Omega''=2\Omega^3- n \xi\Omega+\lambda\Omega^{-3}
\tag{2.9}
\end{equation}
is obtained.

\section{A Class of Moving Boundary Problems}

In \cite{13}, a class of moving boundary problems for an extended integrable mKdV equation incorporating a temporal modulation term was solved exactly via Ermakov--Painlev\'e II symmetry reduction. The moving boundary problem was of a nonlinear Stefan-type, namely
\begin{align}
&v_t+6v^2v_x-v_{xxx}
+\lambda(t+a)^{-2}v^{-4}v_x=0,
\qquad 0<x<S(t),\quad t>0, \nonumber\\
&-v_{xx}+2v^3-\frac \lambda3(t+a)^{-2}v^{-3}
=L_m \dot S S^i,\qquad x=S(t),\quad t>0, \tag{3.1}\\
&v=P_mS^j\qquad\text{on }x=S(t),\quad t>0,\nonumber
\end{align}
together with
\begin{equation}
-v_{xx}+2v^3-\frac \lambda3(t+a)^{-2}v^{-3}
=H_0(t+a)^k 
\qquad\text{on }x=0,\quad t>0.
\tag{3.2}
\end{equation}
Thus, (3.1) and (3.2) govern the boundary flux on $x=S(t)$ and $x=0$ respectively. Therein, the moving boundary $x=S(t)= \gamma (t+a)^{1/3}$ is adopted so that the initial condition requires $S(0)=\gamma a^{1/3}$.

With $v=(\ln w)_x$,
the boundary conditions (3.1) and (3.2) to be imposed on the extended KdV eigenfunction equation (2.1) become
\begin{align}
&-\left(\frac{w_x}{w}\right)_{xx}
+2\left(\frac{w_x}{w}\right)^3
-\frac \lambda3(t+a)^{-2}\left(\frac{w_x}{w}\right)^{-3}
=L_m\dot SS^i,\quad x=S(t), \tag{3.3}\\
&\frac{w_x}{w}=  
P_m S^j\quad\text{on }x=S(t), \tag{3.4}\\
&\left[
-\left(\frac{w_x}{w}\right)_{xx}
+\lambda\left(\frac{w_x}{w}\right)^3
-\frac \lambda3(t+a)^{-2}\left(\frac{w_x}{w}\right)^{-3}
\right] \biggr\rvert_{x=0}
=H_0(t+a)^k.  
\tag{3.5}
\end{align}

\section*{The Boundary Conditions}

\begin{description}
    \item[I]  
\[
-\left(\frac{w_x}{w}\right)_{xx}
+2\left(\frac{w_x}{w}\right)^3
-\frac\lambda 3(t+a)^{-2}\left(\frac{w_x}{w}\right)^{-3}
=L_m \dot SS^i
\]
on $x=S(t)=\gamma(t+a)^{1/3},\quad t>0$.
\smallskip 

\noindent
On substitution of the symmetry reduction ansatz (2.2) there results
\begin{equation}
(t+a)^{-1}
(-\Psi'''+2\Psi'^3-\frac\lambda3\Psi'^{-3} )
=L_m (\frac\lambda3 \gamma^{i+1}(t+a)^{(i-2)/3})
\quad\text{at }\xi=\gamma,
\tag{3.6}
\end{equation}
whence, with $\Omega=\Psi'$, $i=-1$,
\[
\Omega''=2\Omega^3-\frac \lambda 3\Omega^{-3}-\frac{L_m}{3}
\quad\text{at }\xi=\gamma.
\]
In view of the Ermakov--Painlev\'e II symmetry reduction (2.9) this yields
\begin{equation}
L_m=\gamma\Omega(\gamma)-4\Omega(\gamma)^{-3}.
\tag{3.8}
\end{equation}

\item[II]
\[
\frac{w_x}{w}=P_mS^j
\qquad\text{on }x=S(t),\quad t>0 
\]
This condition yields
\begin{equation}
(t+a)^m\Psi'(\gamma)
=P_m\gamma^j(t+a)^{j/3},
\tag{3.9}
\end{equation}
which requires $j=-1$ together with
\begin{equation}
P_m=\gamma\Omega(\gamma).
\tag{3.10}
\end{equation}

\item[III]
\[
\left. \left[
-\left(\frac{w_x}{w}\right)_{xx}
+2\left(\frac{w_x}{w}\right)^3
-\frac  \lambda 3\left(\frac{w_x}{w}\right)^{-3}
\right] \right\vert_{x=0}
=H_0(t+a)^k, \quad t>0.
\]
This requires that
\begin{equation}
(t+a)^{-1}
\left[-\Psi'''(0)+2\Psi'(0)^3-\frac \lambda 3\Psi'(0)^{-3}\right]
=H_0(t+a)^k  
\tag{3.11}
\end{equation}
whence $\lambda=-1$ together with
\begin{equation}
H_0=-\Psi'''(0)+2\Psi'(0)^3-\frac13\Psi'(0)^{-3}
\tag{3.12}
\end{equation}
so that, on use of the Ermakov--Painlev\'e II reduction,
\[
H_0=-\frac 4 3\Omega^{-3}(0).
\tag{3.13}
\]
\end{description}

\section{Conclusion}

\indent
\quad In \cite{14}, wherein Ermakov--Painlev\'e II systems were originally introduced, application was made to the analysis of certain transverse wave motions in generalised Mooney--Rivlin hyperelastic materials. In subsequent developments  Ermakov--Painlev\'e II reductions have been applied  in diverse physical contexts such as Korteweg capillarity theory \cite{15}, cold plasma physics \cite{16} and boundary value problems in multi-ion electrolytic systems \cite{17}.

In \cite{18}, a discretisation of the canonical Ermakov--Painlev\'e II equation was presented. Dirichlet and Robin-type boundary value problems were thereby analysed. With regard to 2+1-dimensional eigenfunctions, in \cite{19} initial boundary value problems for an integrable extension of a Sawada--Kotera equation due to Konopelchenko and Dubrovsky \cite{20, 21} were analysed via a decomposition procedure.

In terms of 2+1-dimensional solitonic systems, Ermakov--Painlev\'e II symmetry reduction of an extension of the canonical modified Kadomtsev--Petviashvili equation has recently been applied in \cite{22} to solve a class of associated moving boundary problems of Stefan-type. Involutory transformations with genesis in autonomisation of Ermakov--Ray--Reid coupled systems \cite{23} and extended to 2+1-dimensions in \cite{24} have been applied therein to derive novel 2+1-dimensional generalized Dym equations with temporal modulation which inherit key solitonic properties.
In \cite{25}, a class of nonlinear moving boundary for a two-component mKdV-type reduction of a coupled NLS system has been shown to admit exact solution via application of a hybrid Ermakov--Ray--Reid symmetry reduction.

\end{document}